# Spin re-winding: Spin dressing technique applied to storage ring EDM method

Yannis K. Semertzidis

## Historical context

The following twelve pages reproduce the October 2007 internal report, retaining its original pagination, text, figures and equations. The report arose from discussions of spin dressing for storage-ring electric dipole moment (EDM) searches, including independent suggestions by David Kawall and Douglas Beck. It is cited in the April 2008 AGS deuteron EDM proposal [P1, Ref. 4, p. 38]. Renewed studies of periodically reversed spin motion in proton storage rings motivate making this earlier work publicly accessible. The term spin re-winding in this report refers to the magnetic-ring scheme described there, which is related to spin refocusing and rotary echoes [P2].

## Refocusing and its limits

The separated-field model in Fig. 2 is particularly instructive. Let $R_a(\theta)$ be a rotation about axis $a$. For a particle with precession angles $\varphi_1$ and $\varphi_2$ before and after a transverse half-turn, the sequence gives

$$R_x(-\pi)\, R_z(\varphi_2)\, R_x(\pi)\, R_z(\varphi_1) = R_z(\varphi_1 - \varphi_2).$$

Each particle returns exactly when its two phase advances agree, even if the advances differ among particles. This requires ideal half-turns. Imperfect pulses, overlapping fields and variations of the effective RF field can leave residual rotations. Equation (1) is a high-frequency approximation. The finite-frequency tuning and orbit-dependent spin coherence time must be evaluated for a real ring, as anticipated on original p. 12.

## EDM readout

Figure 12 illustrates a simulated EDM-induced vertical spin change. On p. 11 the report proposes summing the vertical spin of otherwise matched bunches with opposite RF phases and the same physical EDM. In the ideal magnetic-ring model with a radial drive and initially horizontal spin, this average retains the part odd in the EDM and cancels the ordinary vertical RF response. An unreversed radial magnetic error can survive the same average. Phase-resolved readout can exploit the oscillatory component of the EDM response. The sensitivity projections in the report are conditional on sustained coherence, signal extraction and control of systematic errors.

## Clarifications to the original captions

The spacing of successive minima in Fig. 12 indicates a prominent component near 1 MHz, twice the 0.5 MHz RF drive frequency. The reference to Fig. 9 in the Fig. 13 caption should be to Fig. 11. The historical captions are left unchanged.

## References to the preface

ChatGPT assisted with preparation of this retrospective preface and the archival formatting. The following report dates from 2007.

# Spin re-winding: Spin dressing technique applied to storage ring EDM method

**Yannis K. Semertzidis**

**BNL, October 2007**

## *Abstract*

The spin dressing technique applied to storage ring EDM to be referred to from now on as “spin re-winding” is presented here. The method uses an RF B-field orthogonal to the main dipole magnetic field to rewind the spin so that the $V \times B$ (V is the particle velocity) electric field always probes the EDM in an optimal way. At the same time the method increases the spin coherence time since the spins rewind independently of the spin precession rate. Overall the potential gain in sensitivity is more than two orders of magnitude over the previously considered variations of the storage ring EDM method without considering the effect on the spin coherence time. It can also be applied to a number of different particles, like deuteron, proton, muon, and others.

## *Introduction*

Approximately two years ago David Kawall suggested investigating into the spin dressing technique as a way to effectively change the g-factor of stored particles so that their effective anomalous magnetic moment would be zero. In this case the spin and momentum vectors would always be aligned and the storage ring EDM method would be very sensitive. At the March 2007 BNL program advisory committee (PAC) meeting, the chairman of the PAC, Doug Beck, suggested independently to look into the spin dressing technique to see whether we could take advantage of it. As he said, there are potentially two orders of magnitude one can gain over the resonance EDM technique since the latter benefits only by the velocity modulation amplitude which at the time was thought to be at best at 1%.

Dave Kawall gave an EDM collaboration meeting presentation on the subject [1] describing the technique and the relevant references. In the same meeting I volunteered to investigate the case and see if we could apply it to the EDM search. Here it is…

The aim is to change the effective spin precession rate of a particle located in a dc magnetic field ($B_0$) by applying an oscillatory magnetic field ($B_{rf}$) perpendicular to the dc field as shown in fig. 1. The ratio of the strength of the RF-field and the frequency of the oscillation determines the effective spin precession frequency. Full quantum and classical treatments of the effect are given in [2,3,4,5]. For $\omega_{rf} >> \omega_0$ , where $\omega_0$ is the spin precession frequency in the presence of $B_0$ alone, the modified gyromagnetic ratio is given by

$$\gamma_d^{'} = \gamma_d J_0 \left( \frac{\gamma_d B_{x0}}{\omega_{rf}} \right) \tag{1}$$

where $\gamma_d$ is defined by the equation $\omega=\gamma_d B$ and $\gamma_d=0.4106629\times10^8 s^{-1}T^{-1}$ for the deuteron. $J_0$ is the zeroth order Bessel function and we define $x\equiv\gamma_d B_{x0}/\omega_{rf}$. A list of the gyromagnetic ratio values for some of the most common particles is given in table 1.

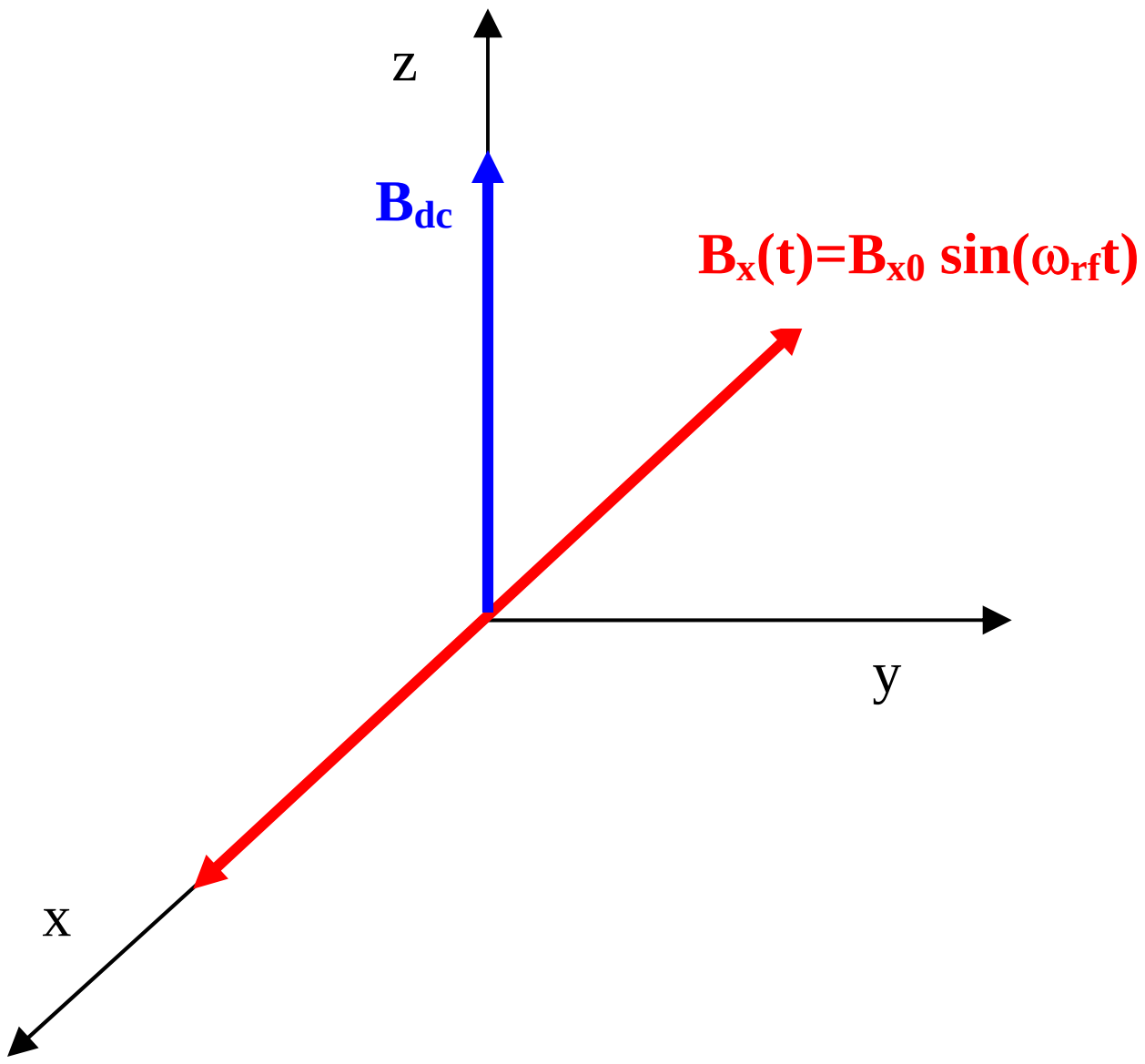

Figure 1. The RF B-field is orthogonal to the main dipole magnetic field.

Table 1. The gyromagnetic ratio values for some of the common particles.

| Particle | Gyromagnetic ratio |
| --- | --- |
| Deuteron | $0.4106629006\times10^8 s^{-1}T^{-1}$ |
| Proton | $2.675222099\times10^8 s^{-1}T^{-1}$ |
| Muon | $8.514525\times10^8 s^{-1}T^{-1}$ |
| Electron | $1.760859770\times10^{11} s^{-1}T^{-1}$ |

## *Qualitative explanation*

An easy way to see how this method works is to assume that the spin points along the OA direction as shown in Fig. 2. Here I will describe the spin motion as the dipole field and the RF-magnetic field are separated in space even though in the tracking program I used that was not true. Let’s assume that it takes time $t_1$ for the spin to precess to OB due to the dc dipole magnetic field. Now we use the RF-magnetic field to rotate the spin to OC within time $t_2$. Assuming there is no vertical spin component of the spin at the start of the precession, the spin at point OC may or may not acquire a vertical component. For an exact $180^0$ rotation with respect to the x-axis it will not acquire a vertical component (assuming no EDM effects here). Then the angle XOB will be equal to XOC. The spin then will precess due to the dc magnetic field within time $t_1$ to OD, which is symmetric to the direction OA with respect to the x-axis. In the mean time, if the RF-magnetic field changes phase it will rotate the spin from OD to OA and the cycle is closed.[1] In that case the spin will effectively freeze, and will be mostly along the x-axis. It is therefore clear that a specific combination of RF-magnetic field strength and RF-frequency is capable of keeping the spin in the same direction. It is also clear that for a particle at rest, the RF-frequency needs to be much higher than the spin precession frequency due to the DC magnetic field, and the RF-magnetic field strength needs to be larger than the dc-field in order to be able to rotate the spin by $180^0$ within a time $t_2 < t_1$.

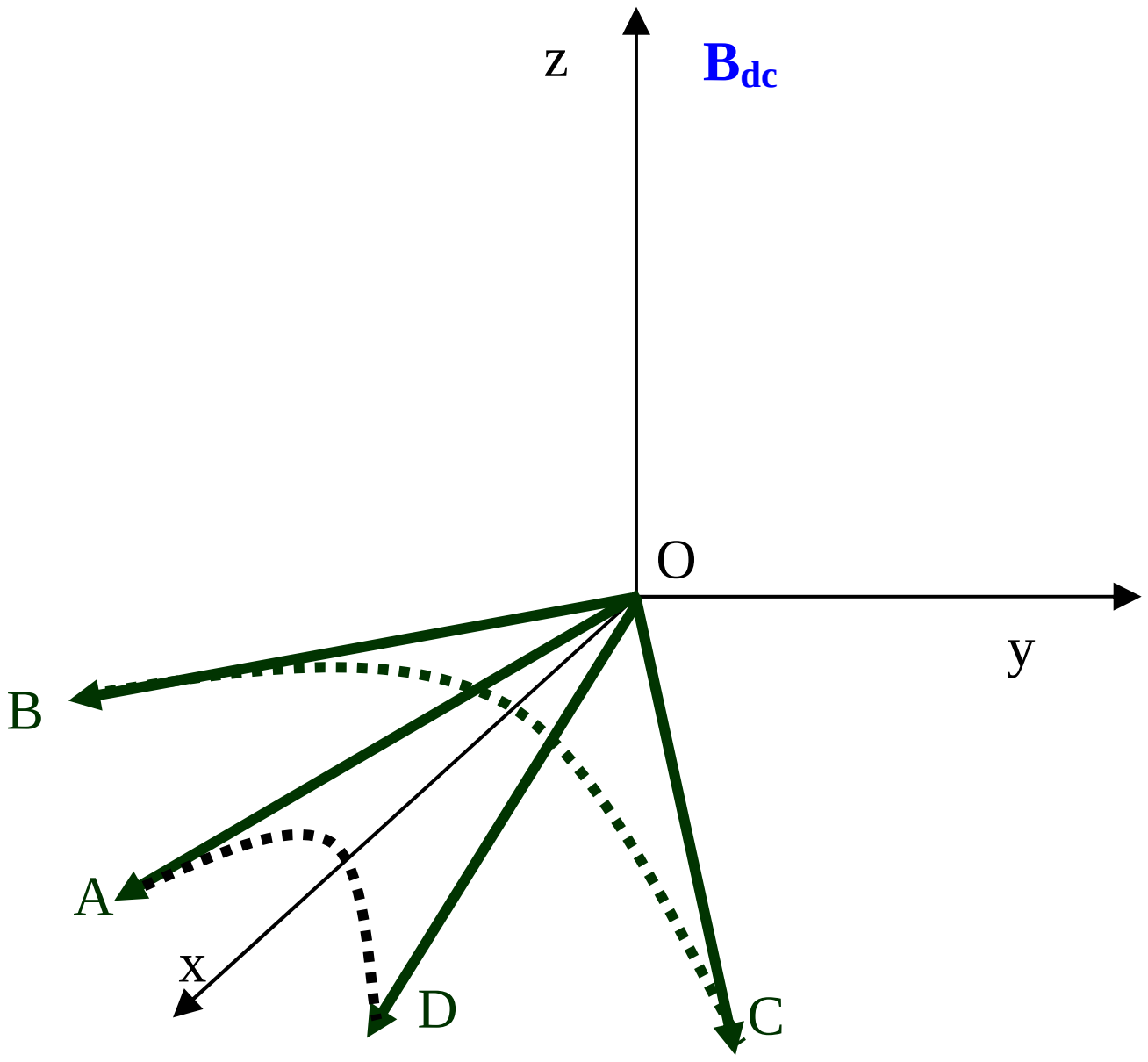

Figure 2. The spin direction first moves from OA to OB due to the dc-magnetic field (see figure 1 for the B-field directions). Then the spin rotates by $180^0$ due to the RF-magnetic field from OB to OC. Next the spin moves from OC to OD due to the dc-magnetic field. The angle XOB is equal to XOC and AOB is the same as the COD. In the meantime the RF-magnetic field flips sign and rotates the spin by $-180^0$ from OD to OA. The angle AOX is equal to DOX. The cycle is closed. If the RF-magnetic field amplitude is larger than the dc-magnetic field and the RF-frequency large compared to the spin precession frequency due to the dc-magnetic field the angles AOB=COD can be kept small and the spin will essentially be stalled mostly along the x-axis.

There are a number of observations we can make:

[1] Even if the original rotation was not exactly $180^0$ and there is a vertical spin component created, the rotation due to $B_{rf}$ with opposite phase will cancel it and no vertical spin component will accumulate without an EDM.

1) It is clear that the spin precession rate due to the dc-magnetic field from OA to OB, which is equal to that going from OC to OD does not need to be the same for all particles to keep their spin in phase. The method keeps them together no matter what their spin precession rate is.
2) The important parameter is the ratio of the RF-magnetic field amplitude ($B_{x0}$) over the RF-frequency ($\omega_{RF}$) which must be kept the same for all particles to keep the spin coherence time as long as possible.
3) If the ratio is not exact, then the system will develop a vertical spin component as well as a residual horizontal spin precession rate. Therefore using the horizontal spin precession rate we can know the growth of the vertical spin due to the RF-magnetic field. At any rate going clockwise (CW) and counter-clockwise (CCW) cancels this background effect as well as flipping the sign of the RF magnetic field. The latter might be more effective since it can be applied at the same time in the same storage cycle (fill).

I have used the spin tracking program, using the spin and velocity equations given by J.D. Jackson’s “Classical Electrodynamics” book, to check the method for a particle at rest.

## *Applying the method to the storage ring EDM method*

**Deuterons at rest**

At first I kept the particle at rest, and have applied a dipole magnetic field of $B_{dc}=0.5$ T. The spin precession frequency is given by

$$\omega_s = 2\pi f_s = \frac{g_d}{2}\frac{e}{m}B_{dc} = \gamma_d B_{dc} \tag{2}$$

and $f_s=3.25$ MHz as also is shown in Fig. 3.

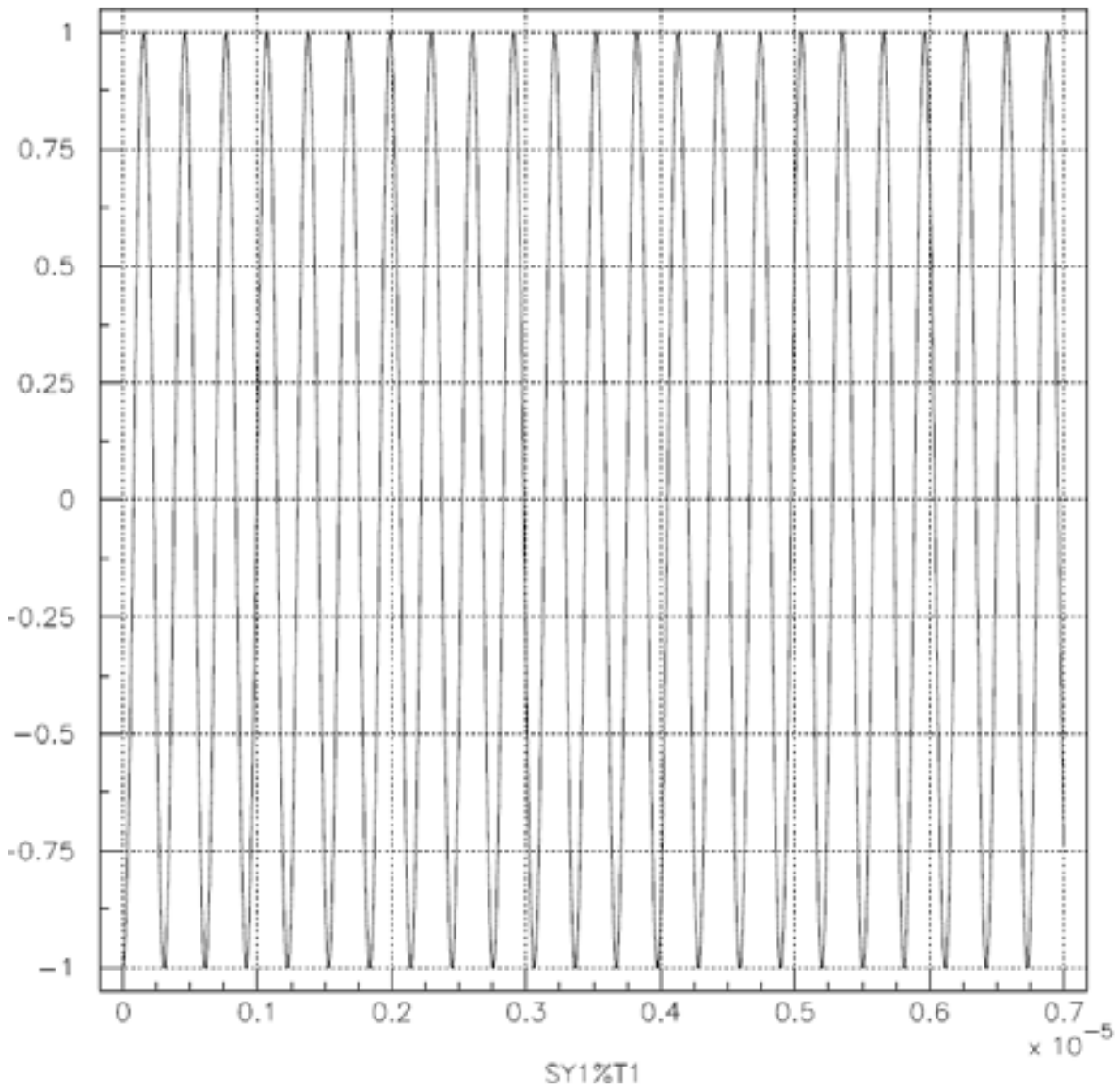

Figure 3. For deuterons at rest the ($s_y$ shown here) spin precession rate in a 0.5 T B-field is 3.25 MHz. This plot is obtained with the tracking program based on the equations given in [6]. The horizontal axis is time in seconds; the full scale is 7 $\mu$s.

Figure 4 shows the horizontal spin precession ($s_y$) for x = 1. Figure 5 shows the same for x=2.315, where the spin mostly freezes. Figure 6 shows the vertical component of spin for x=2.315.

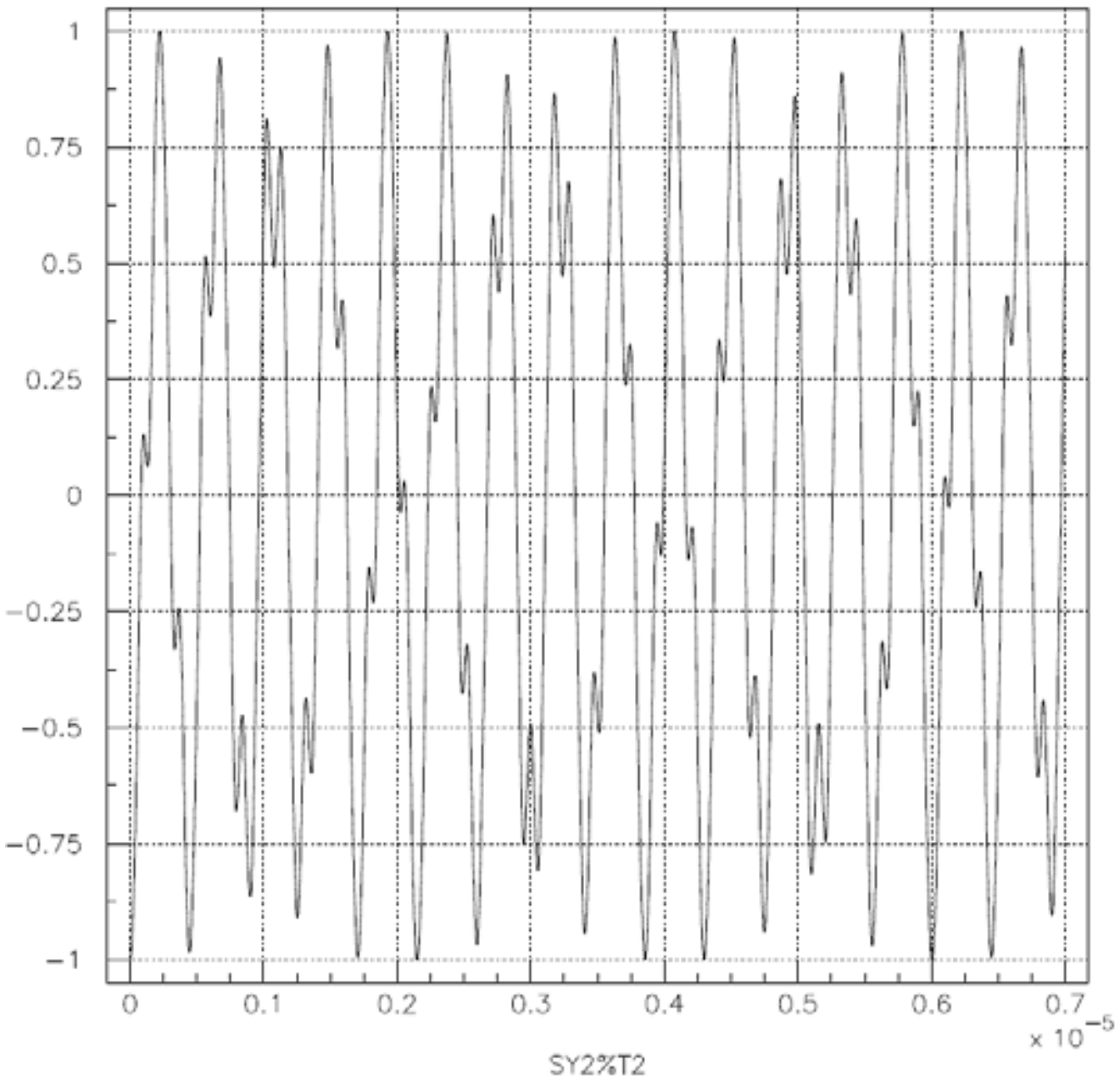

Figure 4. The horizontal spin precession ($s_y$) for x=1.

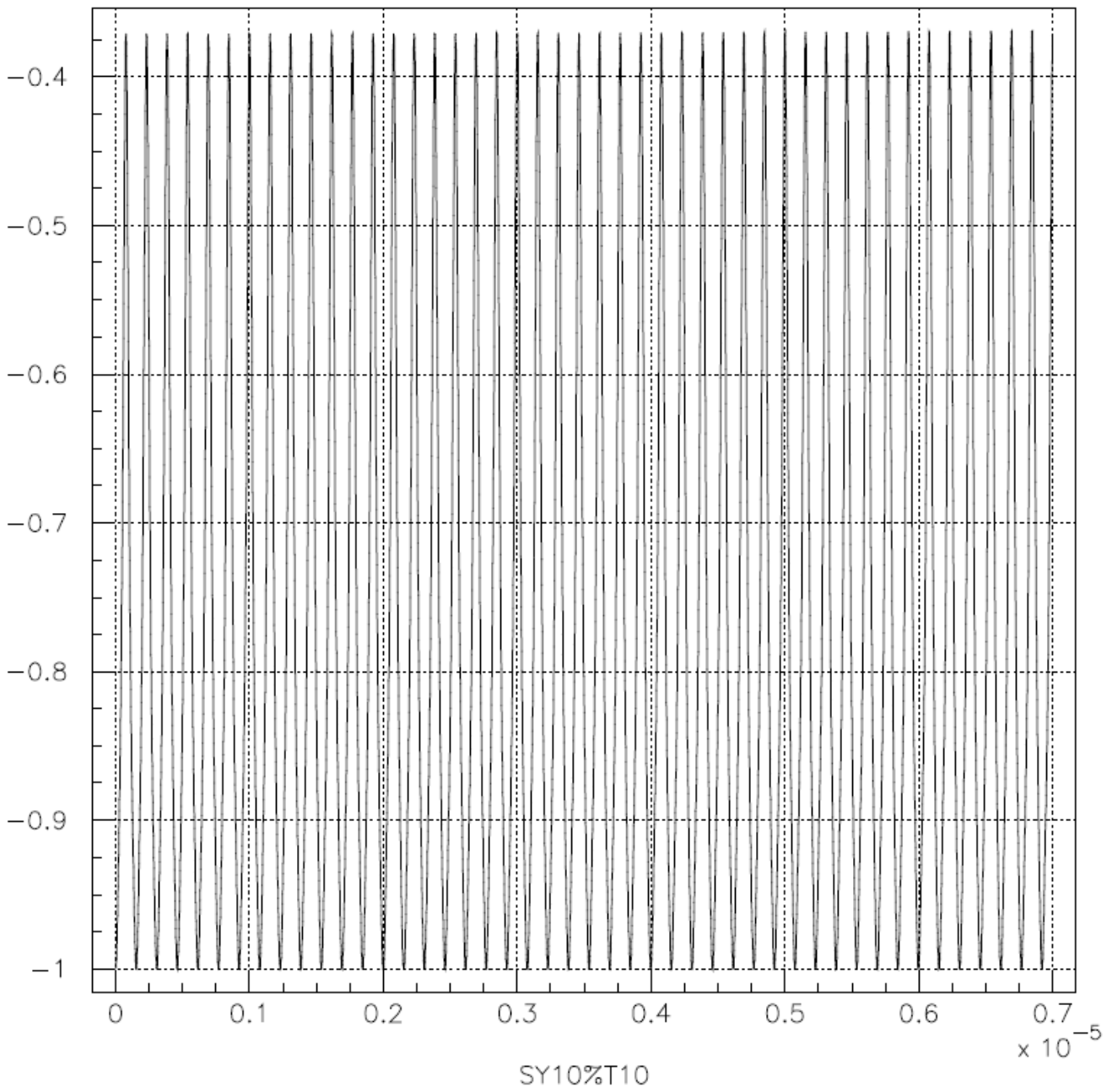

Figure 5. The horizontal spin precession for x=2.315, a condition where the spin mostly freezes. The y component of the spin oscillates between -1 and -0.375 with the RF-frequency (6.5 MHz) used here. Larger values of the RF-frequency and correspondingly stronger values of $B_{rf}$ result in oscillations of much smaller amplitude.

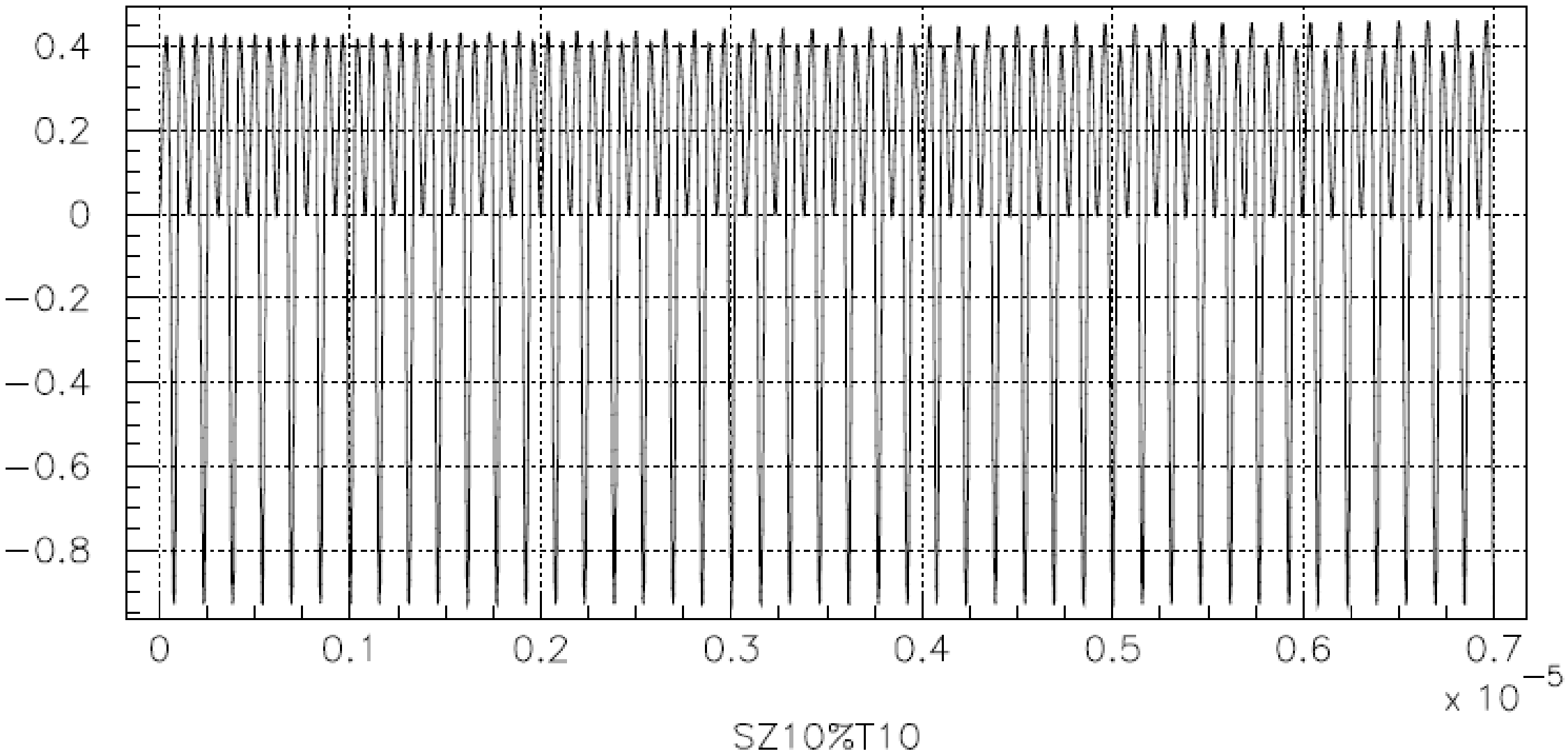

Figure 6. The vertical component of the spin for x=2.315. For much larger RF-frequencies and correspondingly larger values of $B_{rf}$ result to oscillations with much smaller amplitude. The small increase in the amplitude at late times is a reflection of the not exact cancellation of the g-2 precession.

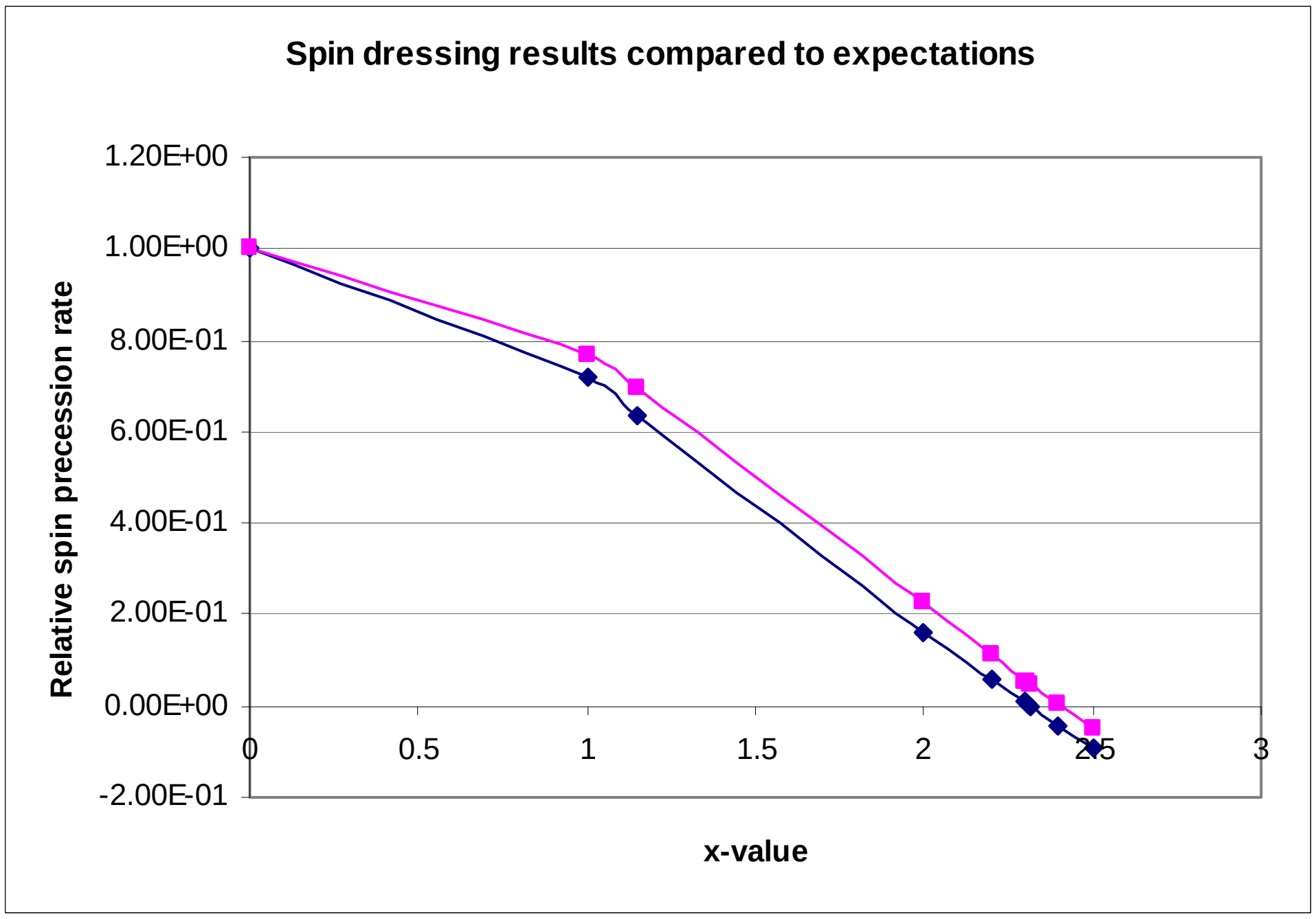

Figure 7. The relative horizontal spin precession rate as a function of x using spin tracking (lower curve) compared to expectation (upper curve). The difference is attributed to the fact that the RF-frequency used here is only twice $\omega_0$ whereas equation (1) is valid for much higher values.

## Deuterons in a storage ring

Some comments:

1) For a sensitive EDM experiment in a storage ring we need to have a large magnetic field in the range of 0.1 to 2 T and take full advantage of the V×B electric field. In order to apply the spin re-winding technique, it requires a $B_{rf}$ amplitude larger than the dc dipole magnetic field. Furthermore the spin precession frequency must be large, of the order of a few KHz (muons) to 1 MHz (deuterons) to a few MHZ (protons). Modulating the $B_{rf}$ with such frequencies, especially in MHz region, might be impractical. However, in a storage ring, the particles move and we can use this fact to effectively modulate the horizontal B-field at the cyclotron frequency. Some modulation of that frequency, maybe at the KHz rate, might be possible to fend-off problems with resonances due to local field imperfections.
2) The relevant horizontal spin precession frequency in a storage ring is the so called g-2 precession frequency and not the direct spin precession frequency. In order for the spin re-winding to work the horizontal B-field needs to oscillating faster than the g-2 precession frequency. In that case there is no loss of sensitivity to the EDM. This is particularly useful for systems with small anomalous magnetic moment like the muon. However, the method can be applied equally well to systems with much larger anomalous magnetic moments, like the deuteron and proton, etc.
3) Since the horizontal $B_{rf}$ field needs to be large it may affect the particle motion. Therefore one would think that the field should be an axial one in order to have a minimal impact on the particle motion. However, it turns out that the EDM signal does not accumulate in that case but rather oscillates with the RF-frequency. The solution is to use a radial $B_{rf}$ which would need to be compensated by an RF vertical electric field.

For this analysis I used the muon g-2 storage ring at BNL as a model, i.e. continuous, weak (magnetic) focusing with n=0.137, R=7.112 m, with a lower dipole magnetic field of $B_{dc}$=0.5 T rather than the 1.45 T used for the muon g-2 experiment. The deuteron momentum is then a little over 1 GeV/c, $\gamma$=1.15, and $\beta$=0.49. Figure 8 shows the horizontal spin precession without spin re-winding. Figure 9 shows the vertical spin component (EDM signal) as a function of time. The vertical spin component does not accumulate with time. Figure 10 shows the horizontal spin precession rate with spin re-winding applied. The horizontal spin oscillates between the values 1 and -0.8 depending on the ratio of $B_{rf}/\omega_{rf}$. Figure 11 shows the vertical spin component which has a large oscillating amplitude as expected.

Figure 12 shows the difference of the vertical spin component between: without and with the EDM effect included. The EDM signal is as expected, accumulating with time. This is explained as follows: When the spin is forward the vertical spin component will go up due to EDM and when the spin is backward the vertical component will go down. When the spin precession happens in the plane the vertical spin component oscillates with the g-2 frequency and does not accumulate with time. With spin re-winding the spin rotates by approximately $180^0$ with respect to the radial axis and the vertical component flips sign.

Therefore when the horizontal component flips sign so does the vertical component and hence the oscillation amplitude grows with time. Even though the original spin direction used for this analysis is forward along the velocity, the case with the spin directed at $90^0$ should also be considered as it might be more beneficial.

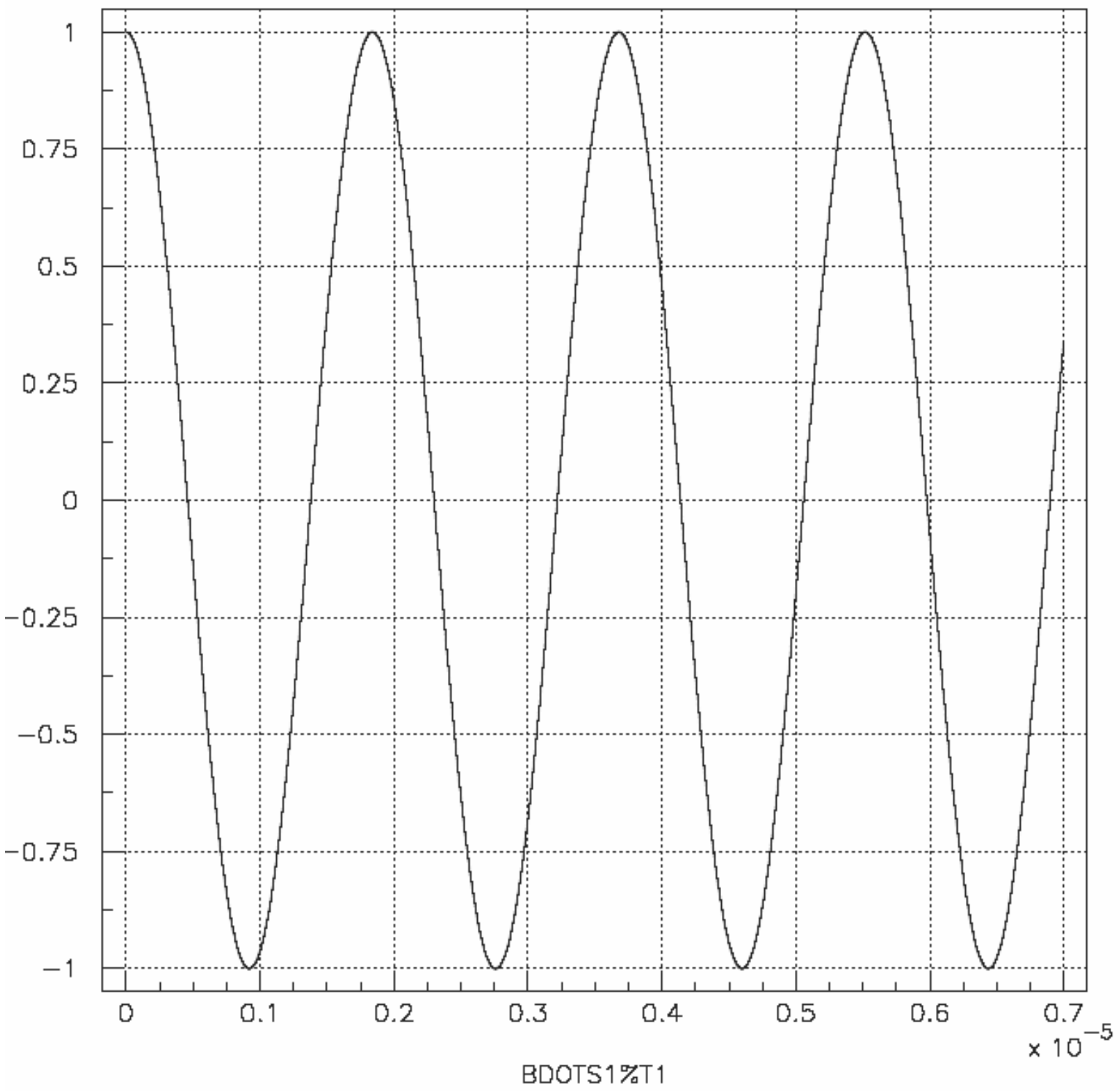

Figure 8. The horizontal spin precession rate without spin re-winding is shown. The deuteron beam parameters are given in text.

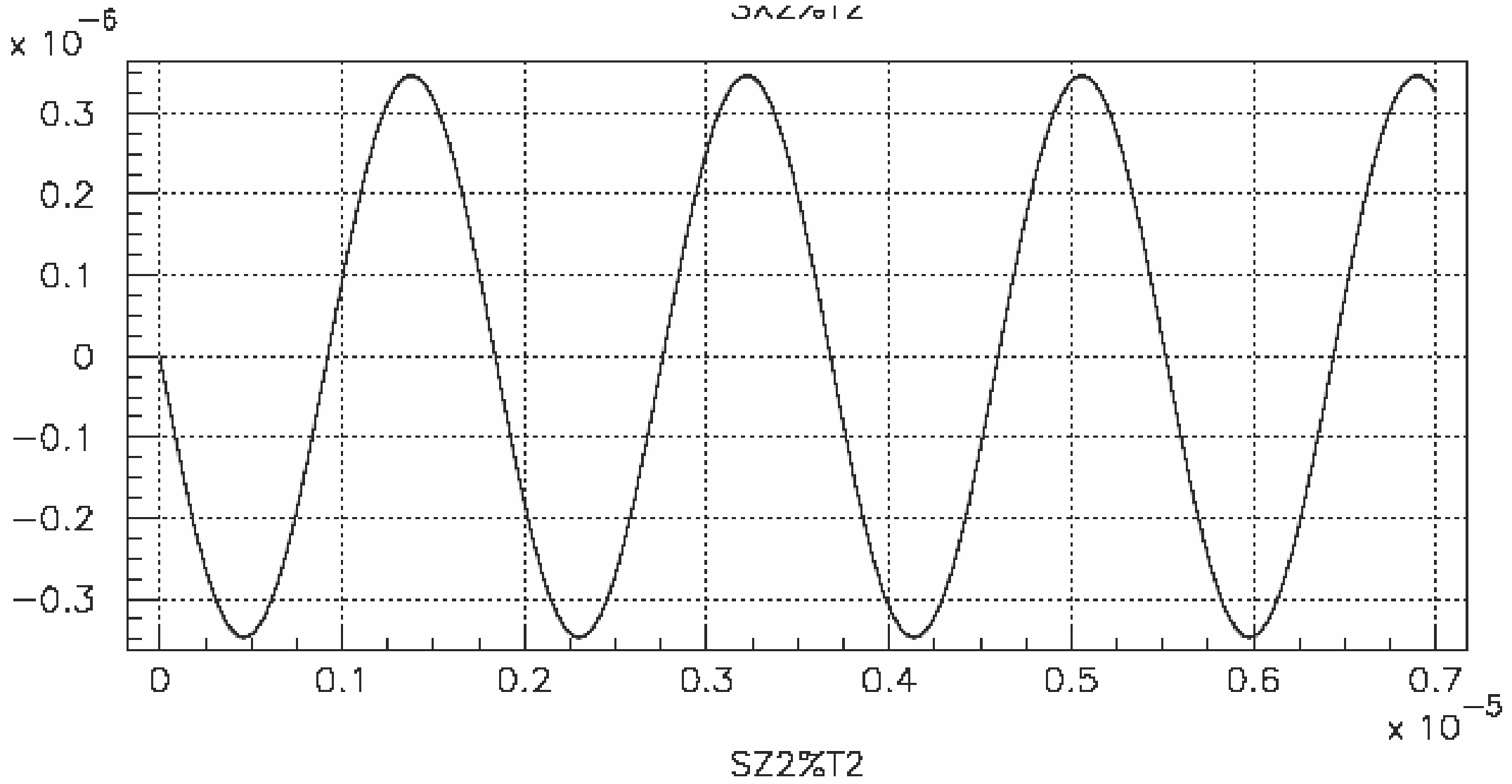

Figure 9. The vertical spin component as a function of time (EDM) signal is shown for an assumed deuteron EDM of $10^{-21} e \cdot cm$. The vertical spin oscillates with the g-2 frequency and does not accumulate over time.

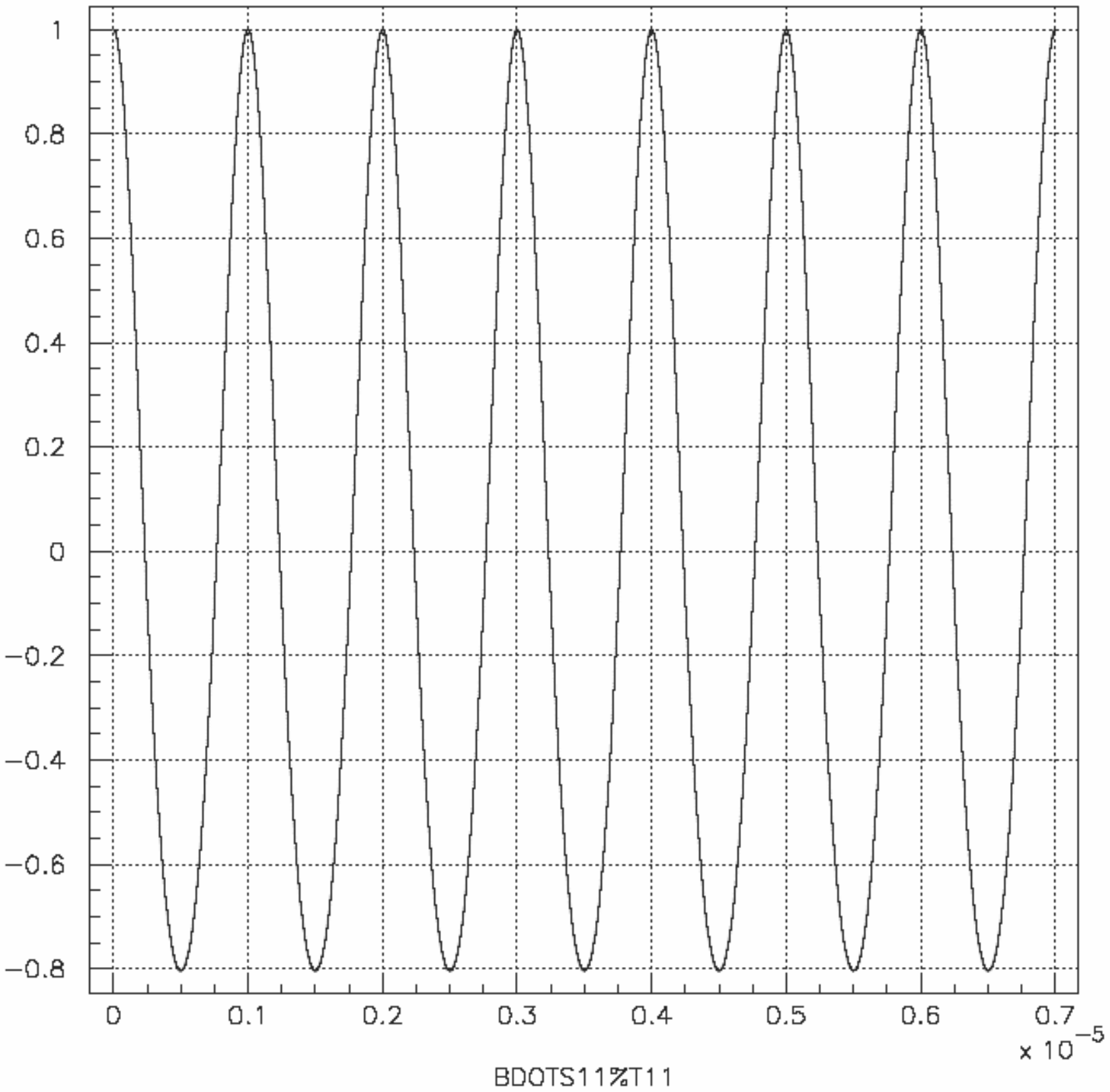

Figure 10. The horizontal spin precession when spin re-winding is applied. The amplitude of $B_{rf}$=0.205T and the $f_{rf}$=0.5 MHz.

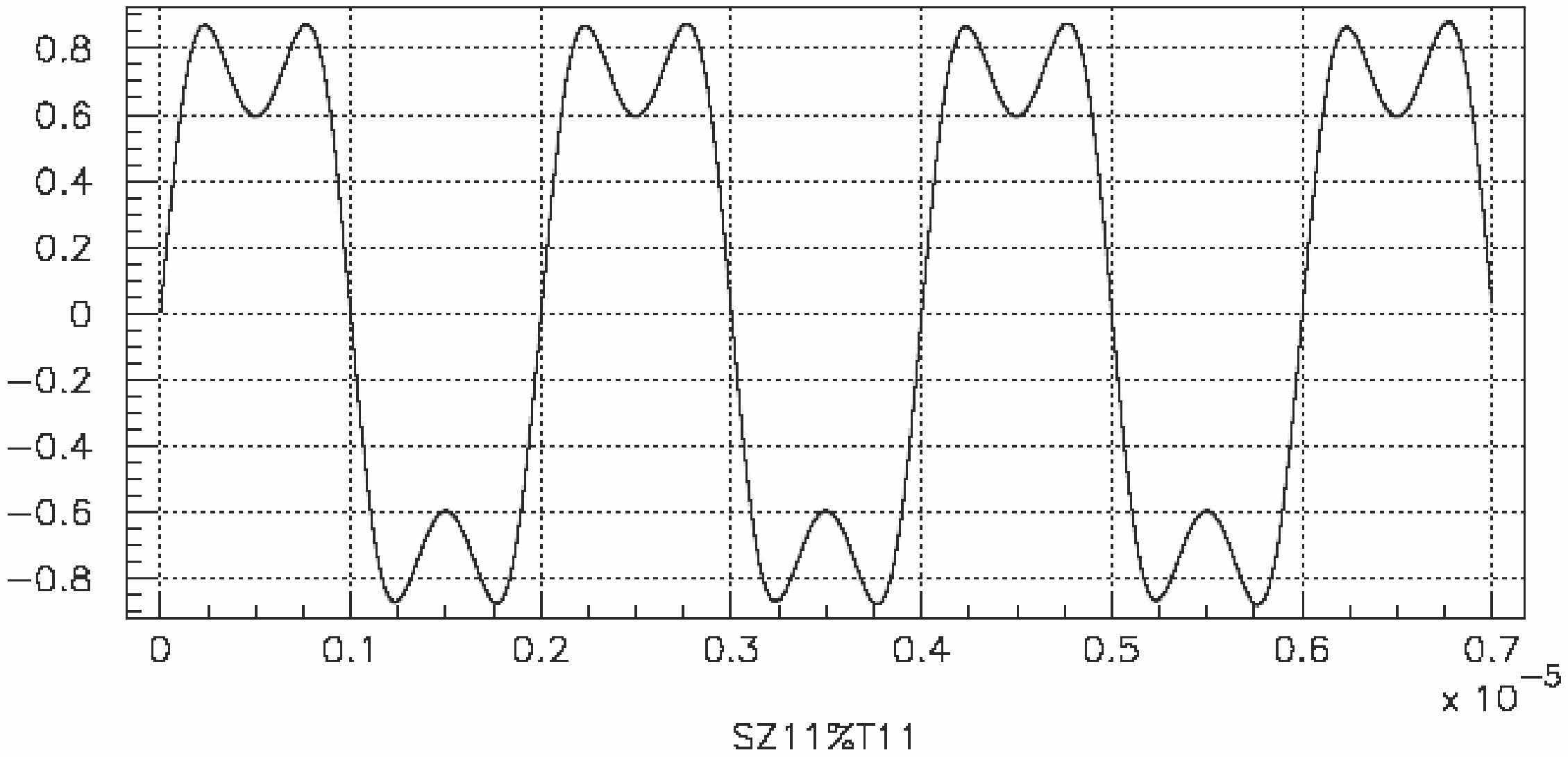

Figure 11. The vertical spin component as a function of time when spin re-winding is applied.

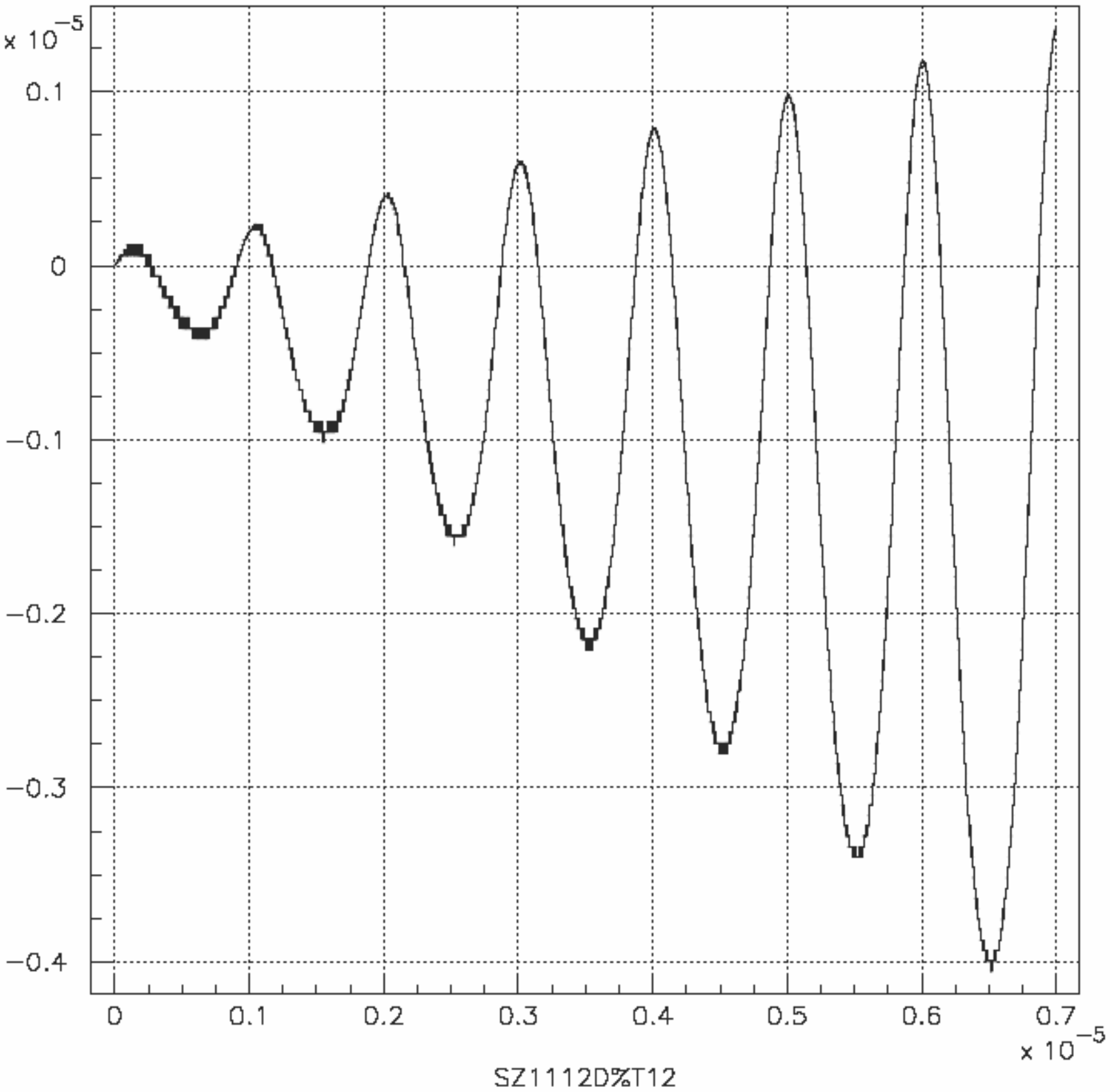

Figure 12. The vertical spin component difference with and without including the EDM term. The EDM term used is at $10^{-21}$e·cm. The oscillation frequency is equal to $f_{rf}$ and the amplitude accumulates with time.

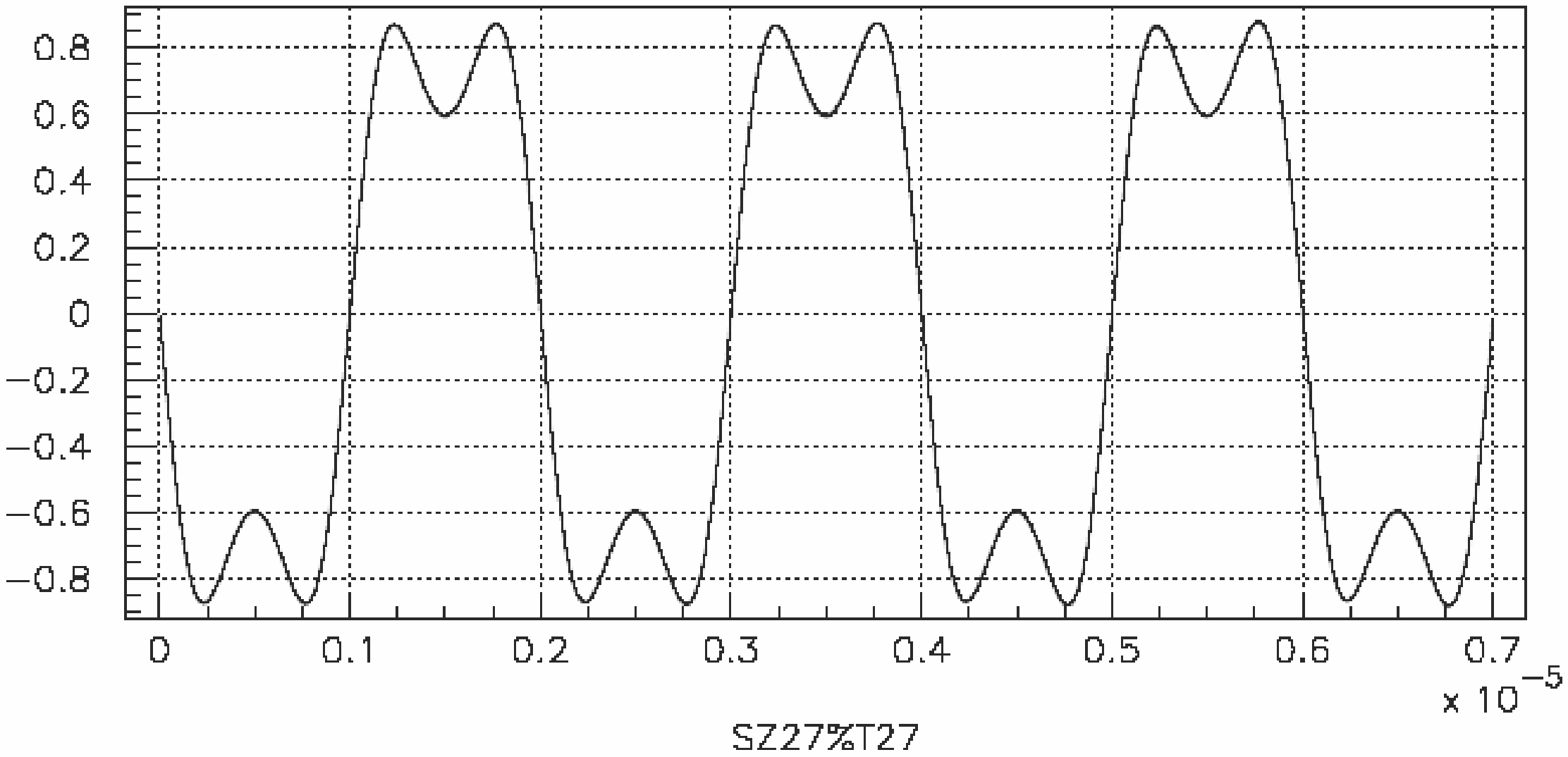

Figure 13. The vertical spin component, when the $B_{rf}$ is shifted by $180^0$, is exactly opposite to that of Fig. 9 whereas the corresponding plot of Fig. 10 does not flip sign, as expected.

A most beneficial way to run would be to have all the deuteron bunches in the same spin direction but the $B_{rf}$ phase would be $180^0$ different for half the bunches. The EDM signal will be the sum of the vertical spin component of all bunches vs. time, and an EDM signal would look as that in Figure 12.

The sensitivity inferred from Figure 12 is 10 $\mu$rad for 1000 s of spin coherence time and $10^{-29} e \cdot cm$, which is one to two orders of magnitude larger than the most sensitive method we have considered so far. However, the electric field required to compensate the vertical motion of the particle due to $B_{rf}$ is rather large and can only be achieved by using RF or traveling wave fields. This optimization still needs to be done.

## Muons in a storage ring

The muons having a small anomalous magnetic moment have a beneficial effect that the RF-frequency value is much reduced and therefore the $B_{rf}$ value can also be very small. The sensitivity to the muon EDM is also increased but this study will be shown at a later write-up.

## Protons in a storage ring

The protons have a very large anomalous magnetic moment ($a=1.8$) which means that their horizontal spin can precess by $2\pi$ about twice per revolution. Nonetheless the spin re-winding technique can be applied to protons requiring a lower momentum beam, assuming the system is limited by the strength of the RF-electric field needed to compensate the $B_{rf}$.

## Advantages over the frozen spin method

The two methods frozen spin and spin re-winding use electric fields to move or compensate the spatial motion of the stored particles in order to increase the sensitivity to EDM. For bunched beams (e.g. deuterons) RF electric fields can be used and fields as much as 50 MV/m and even higher are possible, increasing substantially the sensitivity to the EDM[2].

The main advantages of the spin re-winding method over the frozen spin are

1) Since the E and B-fields are modulated (or can be modulated) at a frequency of our choice, there is no net vertical electric field to worry about as opposed to the frozen spin method.
2) Since the electric field in the frozen spin method needs to be rather uniform in order to avoid even a small vertical component, we decided to use a DC electric field for that case which had as a consequence a reduction in sensitivity and rather a large size storage ring. The spin re-winding method might be able to improve on both those aspects.

---

[2] Thomas Roser suggested using a “snake” to rotate the spin without affecting the beam dynamics of the particles outside the snake. Waldo MacKay suggested using a type 2 snake (a.k.a. spin rotator) to achieve the required rotation along the radial axis. Vadim Ptitsyn is looking over the required strength of the type 2 snake that could achieve this. If this investigation proves successful we would not need the E-field to compensate for the beam dynamics.

3) The spin coherence time due to the dipole magnetic field is not important since the re-winding does not depend on the exact g-2 precession frequency. However, the particles with large horizontal betatron oscillation amplitude will observe a different effective $B_{rf}$ (similar to the pitch correction of the g-2 frequency, depending on the square of the angle) than the particles with small betatron amplitude. Therefore the spin coherence time will have to be estimated again specifically for this case. The radial $B_{rf}$ and the vertical electric field could be appropriately shaped to compensate for this effect.

## Conclusions

The spin re-winding technique, which is the spin dressing technique as applied to storage rings, offers several advantages over the previously considered methods: higher sensitivity to EDM, less sensitivity to known systematic errors and a spin coherence time that promises to be large. It is therefore important to study this method and scrutinize it regarding its sensitivity and systematic errors before we proceed with our proposal for a storage ring EDM experiment.

I acknowledge exciting discussions with Fanglei Lin, Don Lazarus, Waldo MacKay, Thomas Roser, and Vadim Ptitsyn on the subject.